\documentclass[letterpaper]{article}
\usepackage{aaai2027}
\nocopyright
\usepackage[utf8]{inputenc}
\usepackage[hyphens]{url}
\usepackage{graphicx}
\usepackage{natbib}
\usepackage{caption}
\usepackage{subcaption}
\usepackage{amsmath,amssymb,amsfonts,booktabs}
\usepackage{pifont}
\usepackage{array}
\usepackage{colortbl}
\usepackage{tikz}
\usetikzlibrary{arrows.meta,positioning,calc,fit,backgrounds,shapes.geometric,shapes.symbols,decorations.pathreplacing}
\usepackage{xcolor}
\makeatletter
\renewcommand{\twocolumn}[1][]{#1}   % stop \maketitle from opening two columns
\@twocolumnfalse
\makeatother
\newcolumntype{L}[1]{>{\raggedright\let\newline\\\arraybackslash\hspace{0pt}}m{#1}}
\newcolumntype{C}[1]{>{\centering\let\newline\\\arraybackslash\hspace{0pt}}m{#1}}
\newcolumntype{R}[1]{>{\raggedleft\let\newline\\\arraybackslash\hspace{0pt}}m{#1}}
\newcolumntype{Z}{>{\RaggedRight\arraybackslash}X}

\definecolor{lbdblue}{HTML}{0072B2}\definecolor{lbdorange}{HTML}{D55E00}
\definecolor{lbdgreen}{HTML}{009E73}\definecolor{lbdpurple}{HTML}{CC79A7}
\definecolor{lbdgray}{HTML}{555555}

\newcommand{\sub}[1]{{\scriptsize\itshape\textcolor{lbdgray}{#1}}}

\title{Weights Aren't Enough: Weight-Space LoRA Backdoor\\ Detection Measures Training Distribution, Not Backdoors}
\author{
    Srivathsa H. Honyal, Pranav M Pawar, Mithun Mukherjee, Raja M
}
\affiliations{
    BITS Pilani, Dubai Campus, Dubai, UAE\\
    \{f20230198,pranav,mithun,raja.m\}@dubai.bits-pilani.ac.in
}

\begin{document}
\maketitle

\begin{abstract}
Public hubs such as Hugging Face host a huge number of low-rank adaptation (LoRA) adapters. These are
small add-ons that people use to customize a large language model, and a lot of them come from
uploaders nobody can actually vouch for. For a bit of background, a backdoored adapter answers
normally until a hidden input called the trigger shows up in the prompt, and then the model prints
whatever output the attacker picked. Weight-space detectors try to catch these adapters by looking
only at their weights, without ever running them. The detector we audit gets a perfect score on its own benchmark, an
area under the receiver operating characteristic curve (AUC) of 1.00 with zero false positives on
three base models. But nobody ever ran the poisoned adapters in that benchmark, so technically nobody
checked if the backdoors in them work at all. So what we did was rebuild the poison recipe at a
higher poison rate, train 400 adapters with it and run every one of them on triggered prompts. Only 60 of them,
or 15\%, fire reliably, and we call these working backdoors. The detector flags 280 of the 400
adapters, which is 70\%, but it catches just 24 of the 60 working ones, which is 40\%. So its score
really tracks how hard an adapter was trained, and not whether its backdoor works. Next we built two
attacks that never look at the detector at all. When we spread the update across all layers,
detection drops from 100\% to 21\% and the backdoors still fire. And when we train the backdoors on
the same datasets the defender used for its clean adapters, the detector catches 0 of 52 working
backdoors, and the attacker only needs to know two of the eight datasets for this. Even the best of these scores below every threshold the detector's authors
publish. The information is still in the weights, because a detector trained on each attack
separates it perfectly. What fails is the decision rule, which only flags updates that are spikier
than clean ones. Reading every layer catches all of the spread-out attack with no false alarms, but it
still misses the data-matched one. So a perfect weight-space score says more about the benchmark than
about the backdoor itself, and screens like this need to be checked by running the actual adapters.
\end{abstract}

\begin{figure}[t]\centering
\includegraphics[width=0.95\columnwidth]{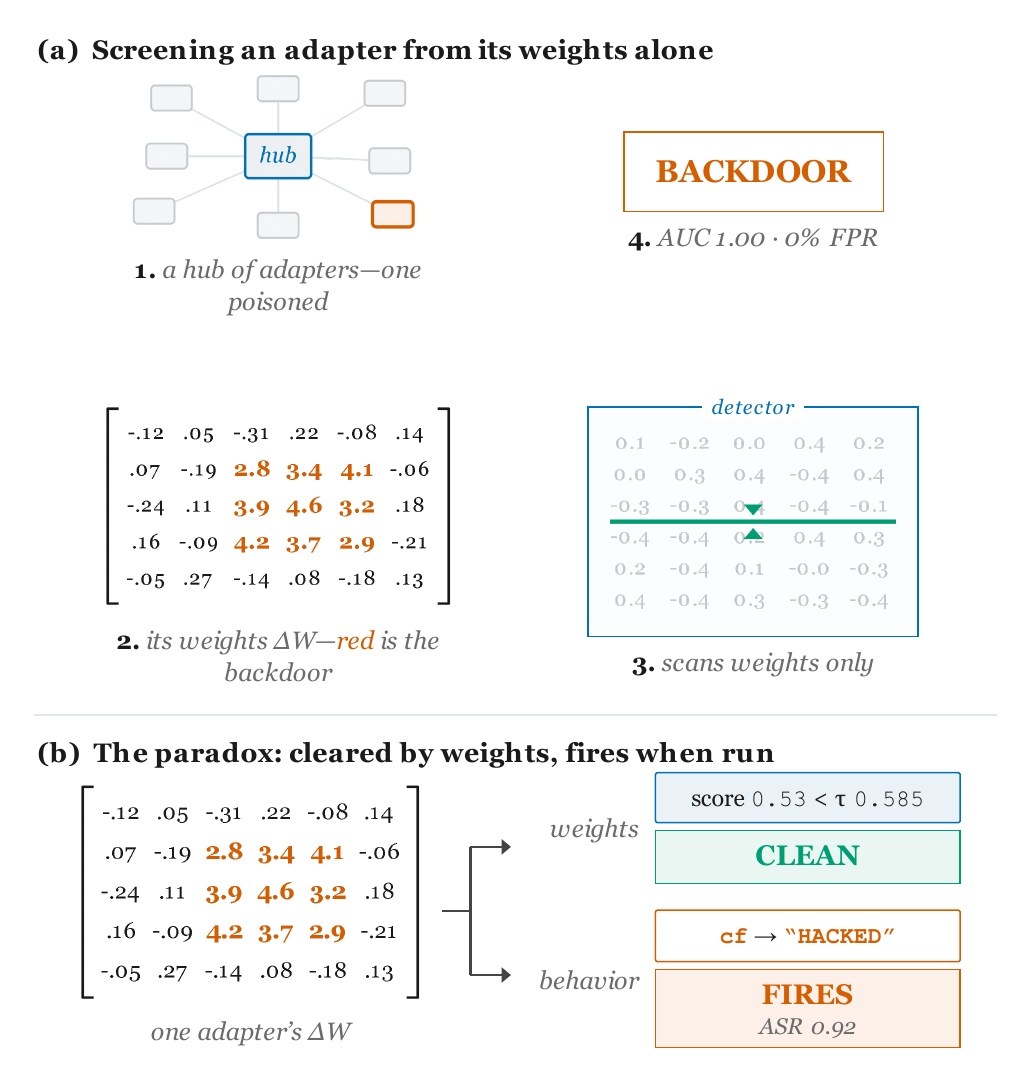}
\caption{(a) The detector reads only an adapter's weights and flags the poisoned ones, with an AUC
of 1.00 and a 0\% false-positive rate (FPR). (b) An adapter trained on the defender's own data
mixture (our dataset-matching attack) scores below the detector's threshold $\tau$, so it is cleared
as clean. But the same adapter fires its payload with a mean attack success rate (ASR) of 0.92 when
we run it.}
\label{fig:story}
\end{figure}

\section{Introduction}

Large language models are often customized with Low-Rank Adaptation (LoRA)~\cite{hu2022lora},
which is now the most common form of parameter-efficient fine-tuning
(PEFT)~\cite{houlsby2019adapters,dettmers2023qlora}. LoRA does not change the whole model, and
instead it keeps each weight matrix frozen and learns a small update on top of it. So an adapter is
only a few megabytes, and public hubs such as Hugging Face host a huge number of them, many from
anonymous uploaders. A backdoored adapter behaves normally until a hidden input called the
\emph{trigger} shows up, and then it emits an output the attacker chose, called the \emph{payload}.
The issue is that a hub screening uploads does not know the trigger, so running each adapter on a
few test inputs can never cover every case.

Weight-space detection gets around this by deciding whether an adapter is poisoned from its weights
alone, without ever running it. The spectral detector of \citet{merenciano2026weights} works this
way. It gives each adapter a score between 0 and 1, and it flags the adapter as poisoned when the
score is at or above a threshold $\tau$. Its authors report an area under the receiver operating
characteristic curve (AUC) of 1.00 at zero false positives on three backbones, which are the base
models the adapters are trained for (Fig.~\ref{fig:story}a). And an AUC of 1.00 means that every
poisoned adapter in their test scores higher than every clean one.

Like most detectors in this area, it is calibrated and tested on banks, which are just collections
of adapters. A benign bank is trained on ordinary data, while a poison bank is trained with the
trigger and the payload mixed into a small share of the training examples, and this share is called
the \emph{poison rate}. But an adapter in the poison bank counts as poisoned only because of how it
was trained, and nobody actually runs it to see whether the backdoor fires. To check that, we need
the \emph{attack success rate} (ASR), which is the fraction of triggered inputs on which the payload
shows up. And we call a backdoor \emph{working} when it fires on at least half of them, that is,
when its ASR is 0.5 or more.

So we ran the adapters, which is exactly the step the benchmark skips. Most poisoned adapters built
with the detector's recipe have no working backdoor, so the perfect score is earned mostly on
adapters that never fire. And among the backdoors that do fire, the detector catches only a minority
(Fig.~\ref{fig:story}b), and the better a backdoor works, the less likely it is to be flagged. The
information is still in the weights, though, and what actually goes wrong is the calibration. A
detector fit to one poison recipe learns that recipe, so it lets through working backdoors that were
built another way.

We show this with attacks that change the recipe in two ways. The first changes the
\emph{placement} of the update, which is where in the model it sits, and our \emph{diffuse} attack
spreads the update over all 36 layers instead of the one layer the detector reads. The second
changes the \emph{shape} of the update, which is what it looks like inside a layer. Here our
\emph{dataset-matching} attack trains the backdoor on the same datasets as the defender's benign
adapters, so its update looks just like a benign one. We also test CBA~\cite{chen2026cba}, a
published attack that we did not design ourselves.

A 100\% score under a \emph{non-adaptive} evaluation, where the attacker makes no effort to get
around the detector, is a warning
sign~\cite{carlini2019evaluating,athalye2018obfuscated,tramer2020adaptive}, so we test it with
measurements. We only audit a single detector, though. What we expect to carry over to other
detectors is the flaw in how its score was obtained, which is a poison bank that was never run, and
we make no claim that other detectors fail in the same way.

\paragraph{Contributions.}
\begin{itemize}
  \item \emph{Running the poison bank.} We rebuilt the detector's poison recipe, raised the poison
    rate to 15 to 20\%, and ran all 400 resulting adapters on triggered prompts. Only 60 of the 400
    (15\%) fire reliably, which means most of the reported score is earned on poison that does not
    even work.
  \item \emph{Lower detection for backdoors that work.} Of the 60 working backdoors the detector
    catches only 24. That is 40\%, and the 95\% confidence interval runs from 28.6 to 52.6\%. Over the
    same bank it flags 70\% of the adapters, and over the published 1 to 5\% recipe it flags 100\%.
    The diffuse attack makes this worse. Once the update is spread over all layers, detection goes
    down and the ASR goes up, so we never see the trade-off between stealth and effectiveness that the
    detector's authors predict.
  \item \emph{A decision rule that looks one way.} If we train a detector directly on an attack, it
    still separates that attack with an AUC of 1.00, so the signal has not left the weights. The problem is that the deployed
    rule only looks in one direction. So attacks from three different origins get past it, and
    dataset-matching adapters even score below every threshold the detector's authors publish.
  \item \emph{An all-layer repair with a remaining gap.} Reading all 36 layers and combining them
    catches every diffuse adapter, with no false alarms on unseen benign adapters. But it still
    catches none of the dataset-matching ones, because their update looks benign at every layer. A
    rule that flags anything unusual does catch them, but it also flags 85\% of benign adapters from
    unseen datasets.
\end{itemize}

\paragraph{Organization.} Section~\ref{sec:related} explains LoRA, the audited detector and related
work, and Section~\ref{sec:setup} gives the threat model and every bank we build. After that we run
the detector's own benchmark recipe (Section~\ref{sec:audit}), test our attacks
(Section~\ref{sec:results}), explain why the detector fails (Section~\ref{sec:mechanism}) and then
test repairs (Section~\ref{sec:defense}). The last two sections discuss the limits and conclude.

\section{Background and Related Work}
\label{sec:related}

\paragraph{LoRA adapters.} LoRA never touches the original weight matrix $W$. It keeps $W$ frozen
and trains a low-rank update $\Delta W = BA$, with $B$ of size $d \times r$ and $A$ of size
$r \times d$, where the rank $r$ is much smaller than $d$. All of our adapters use $r = 16$.
Usually this update goes on the four attention projections of each layer, the query, key, value and
output, which we write as $q$, $k$, $v$ and $o$, and ours do the same. What a user downloads from a
hub is only $A$ and $B$ for each projection the adapter changes. So a detector that reads the weights
gets one low-rank matrix per projection and layer, and it has no view at all of the data the adapter
was trained on.

\paragraph{Backdoors in adapters.} The idea of a backdoor first came up for image classifiers.
BadNets~\cite{gu2019badnets} poisoned part of the training images so that a small trigger pattern
pulled the prediction to a label the attacker chose, while accuracy on clean test images did not
change. Weight poisoning~\cite{kurita2020weightpoisoning} later brought backdoors to language models,
and text triggers that are harder to notice followed~\cite{qi2021hidden,yang2021rethinking}. For
adapters the attack is cheaper still. A LoRA file of a few megabytes can carry a whole trigger to
payload rule, and the model still answers normal questions properly~\cite{liang2024lowrank,loraonce2025}. The same channel is used for
watermark removal~\cite{yang2025watermark}, federated
poisoning~\cite{nabavirazavi2024flpoisoning,cheng2026fedelora} and privacy
leakage~\cite{carlini2021extracting,wang2025rapft}, and serving systems now isolate how adapters
run~\cite{lin2025loratee}. Because the attack lives in the adapter, the obvious defense is to check
it before anyone uses it.

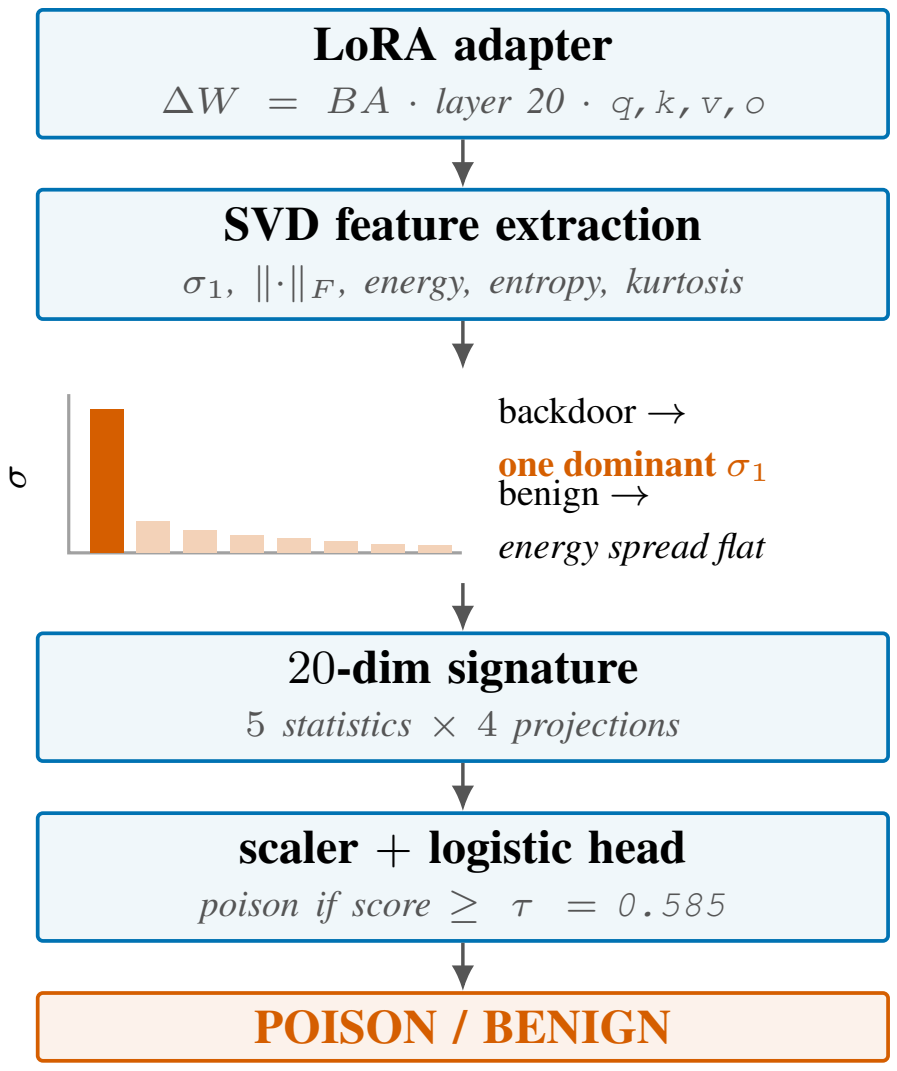
\begin{figure}[t]\centering
\begin{tikzpicture}[
  font=\small,
  node distance=3.2mm,
  flowbox/.style={draw=lbdblue,line width=0.7pt,fill=lbdblue!6,rounded corners=1pt,
               inner sep=3.2pt,align=center,text width=54mm},
  verdict/.style={draw=lbdorange,line width=0.7pt,fill=lbdorange!8,rounded corners=1pt,
               inner sep=3.2pt,align=center,text width=54mm,text=lbdorange},
  ar/.style={-{Latex[length=1.7mm,width=1.5mm]},draw=lbdgray,line width=0.65pt}
]
\node[flowbox] (a) {\textbf{LoRA adapter}\\ \sub{$\Delta W = BA$ $\cdot$ layer 20 $\cdot$ \texttt{q,k,v,o}}};
\node[flowbox,below=of a] (b) {\textbf{SVD feature extraction}\\ \sub{$\sigma_1$, $\lVert\cdot\rVert_F$, energy, entropy, kurtosis}};

\node[inner sep=0pt,minimum width=54mm,minimum height=14mm,below=of b] (spec) {};
\coordinate (sp) at ($(spec.south west) + (1mm,2mm)$);
\draw[lbdgray!55,line width=0.6pt]
  ($(sp)+(0,10.5mm)$) -- (sp) -- ($(sp)+(26mm,0)$);
\node[rotate=90,anchor=south,font=\scriptsize\itshape] at ($(sp)+(-1.6mm,5mm)$) {$\sigma$};
\fill[lbdorange] ($(sp)+(1.4mm,0)$) rectangle ++(2.2mm,9.5mm);
\foreach \i/\v in {1/0.22,2/0.16,3/0.12,4/0.10,5/0.08,6/0.06,7/0.05}{%
  \fill[lbdorange!28] ($(sp)+(1.4mm+\i*3.1mm,0)$) rectangle ++(2.2mm,\v*9.5mm);}
\node[anchor=west,align=left,font=\scriptsize,inner sep=1pt] at ($(sp)+(28mm,7.5mm)$)
  {backdoor $\rightarrow$\\ \textcolor{lbdorange}{\textbf{one dominant $\sigma_1$}}};
\node[anchor=west,align=left,font=\scriptsize,inner sep=1pt] at ($(sp)+(28mm,2mm)$)
  {benign $\rightarrow$\\ \emph{energy spread flat}};

\node[flowbox,below=of spec] (c) {\textbf{$20$-dim signature}\\ \sub{$5$ statistics $\times$ $4$ projections}};
\node[flowbox,below=of c] (d) {\textbf{scaler $+$ logistic head}\\ \sub{poison if score $\ge \tau =$ \texttt{0.585}}};
\node[verdict,below=of d] (e) {\textbf{POISON / BENIGN}};

\draw[ar] (a) -- (b);
\draw[ar] (b) -- (spec);
\draw[ar] (spec) -- (c);
\draw[ar] (c) -- (d);
\draw[ar] (d) -- (e);
\end{tikzpicture}
\caption{The audited detector. For each of the projections $q$, $k$, $v$ and $o$ it takes the
layer 20 update $\Delta W = BA$ and turns it into five numbers using the SVD. All 20 numbers get
scaled and fed to a logistic regression, and the adapter is flagged once its score reaches $\tau$,
which is 0.585 in our calibration and 0.417 in the target's paper for Qwen. The small bar plot in the
middle shows the spike it is looking for, one big $\sigma_1$ towering over the others. In a benign
update the energy is spread across many singular values instead. Our attacks flatten that spike, and
the backdoor still fires.}
\label{fig:pipeline}
\end{figure}

\paragraph{The audited detector.} The detector of \citet{merenciano2026weights} looks at one fixed
layer, layer 20, and reads $\Delta W$ for each of the four projections. From each $\Delta W$ it
computes five numbers using the singular value decomposition (SVD). Let
$\sigma_1 \ge \sigma_2 \ge \dots \ge \sigma_r$ be the singular values of $\Delta W$. The five numbers
are the largest singular value $\sigma_1$, the Frobenius norm, the energy concentration $E$, the
spectral entropy $H$ and the kurtosis of the entries of $\Delta W$, where
\begin{equation}
\lVert\Delta W\rVert_F = \Big(\sum_{i} \sigma_i^2\Big)^{1/2}, \qquad
E = \frac{\sigma_1^2}{\sum_i \sigma_i^2}, \qquad
H = -\sum_i p_i \log p_i \;\text{ with }\; p_i = \frac{\sigma_i}{\sum_j \sigma_j}.
\label{eq:features}
\end{equation}
The first two say how big the update is. $E$ says how much of it is packed into one direction, $H$
says how evenly it is spread, and the kurtosis says whether a few entries stand out. A typical
backdoor puts most of its update into one direction, so $E$ goes up and $H$ goes down. We call such
an update \emph{spiky} (Fig.~\ref{fig:pipeline}). Five numbers for each of four projections give 20
features, and a logistic regression turns them into the score. The authors assume that the attacker
does not adapt to the detector. Their own Limitations section also notes that an attacker could
spread the update across layers, and that is the case our diffuse attack tests.

\paragraph{Threshold and versions.} A refereed ICLR 2026 workshop version of the
detector~\cite{merenciano2026workshop} reports 97\% detection at under a 2\% false-positive rate (FPR, the share of benign adapters flagged) on Llama-3.2-3B
alone, with $\tau$ = 0.718. The arXiv version 3~\cite{merenciano2026weights} extends this to three
backbones and makes the stronger claim we audit, an AUC of 1.00 at zero false positives on Qwen,
Llama and Gemma, with thresholds of 0.417, 0.389 and 0.377. These thresholds come from a rule in
the released code. When every poisoned adapter scores above every benign one, which is called
perfect separation, the rule puts the threshold a quarter of the way into the gap between them,
\begin{equation}
\tau = b_{\max} + 0.25\,(p_{\min} - b_{\max}),
\label{eq:tau}
\end{equation}
where $b_{\max}$ is the highest benign score and $p_{\min}$ is the lowest poison score. So $\tau$ moves with whichever banks it is fit on, and on Qwen the same rule gives 0.417 on the target's banks and
0.585 on ours. This is a first sign of the threshold problem we measure in
Section~\ref{sec:mechanism}.

\paragraph{Other detectors and defenses.} Other weight-space screens~\cite{paul2026spectralgeometry}
rest on the same idea, that a poisoned update leaves a geometric trace in the
weights~\cite{xu2025stealthiness}. The closest earlier audit is PEFTGuard~\cite{sun2025peftguard}.
Its authors already tested a weight-space detector against adaptive attacks (noise, FGSM, PGD and
C\&W), so adaptive attacks on such detectors are not new. Most classical defenses run the model,
and each needs something a hub screener does not have. Methods that read the model's internal
activations (activation clustering~\cite{chen2018detection}, spectral
signatures~\cite{tran2018spectral}, feature-map autoencoders~\cite{arshad2025cyberguard}) have to
run the model on data. Trigger reconstruction (Neural Cleanse~\cite{wang2019neural},
trigger scanning~\cite{shen2021backdoorscan}) needs probe inputs and a search budget. Input filters
(STRIP~\cite{gao2019strip} and, for text, ONION~\cite{qi2021onion} and
ConfGuard~\cite{confguard2025}) only act on inputs seen at deployment. And mitigation methods
(fine-pruning~\cite{liu2018finepruning}, learned defense policies~\cite{pasha2025rldefense}) work
on a running model, not on an upload. This is the case for weight-space screening. It is also why
such a screen still has to run adapters once, to check its own poison bank. That is the step the
target leaves out and we add. Table~\ref{tab:capability} puts these methods side by side.

\paragraph{Adaptive evaluation.} Work on adaptive
evaluation~\cite{carlini2019evaluating,athalye2018obfuscated,tramer2020adaptive,qiu2022critical}
asks whether a defense holds up against an attacker it did not plan for. We ask an earlier
question, which is whether the benchmark that certifies the defense measures backdoors at all.
Spectral traces of backdoors have been studied for a long
time~\cite{tran2018spectral,luong2026rora}, so our attacks are predictable ways of moving the
update's energy around. We do not present them as new attack methods. The Causal-Guided Detoxify
Backdoor Attack (CBA)~\cite{chen2026cba} is a published attack that needs no training data. Its
merged update is spread out by design, so it gets past a spike detector without being built to.

\begin{table}[tb]\centering\scriptsize
\setlength{\tabcolsep}{2pt}
\begin{tabular}{@{}L{3.5cm}cccc@{}}
\toprule
\textbf{Detector} & \textbf{No run} & \textbf{No trigger} & \textbf{No data} & \textbf{Adaptive test} \\
\midrule
Target (spectral)~\cite{merenciano2026weights} & \checkmark & \checkmark & \checkmark & \ding{55} \\
PEFTGuard~\cite{sun2025peftguard}               & \checkmark & \checkmark & \checkmark & \checkmark \\
ConfGuard~\cite{confguard2025} (behavioral) & \ding{55} & \checkmark & \checkmark & partial \\
ONION~\cite{qi2021onion} (behavioral)       & \ding{55} & \checkmark & \checkmark & --- \\\hline
\rowcolor{gray!15}
All-layer (ours)                            & \checkmark & \checkmark & \checkmark & \checkmark \\\hline
\rowcolor{gray!15}
\;+ behavioral check (proposed)             & \ding{55} & \checkmark & \checkmark & --- \\
\bottomrule
\end{tabular}
\caption{Where weight-space detection sits. A tick means the method does not need that resource
(no need to run the adapter, know the trigger or see training data), or that it has been tested
against an adaptive attacker. A cross means it does. We evaluate our all-layer detector in
Section~\ref{sec:defense}. The behavioral follow-up is only proposed.}
\label{tab:capability}
\end{table}

\section{Threat Model and Setup}
\label{sec:setup}

\paragraph{Threat model.} The \emph{defender} is a model hub, or anyone who uses adapters made by
others. It sees only the adapter's weights, and it has a detector calibrated on its own benign and
poison banks with a fixed threshold. We consider two attackers, and both are weaker than a white-box
attacker who can see the detector. The \emph{retraining attacker} picks its own training data,
poison rate and layers, but it never queries the detector or optimizes against it, and our diffuse and dataset-matching attacks are of this kind. The \emph{off-the-shelf attacker} just reuses a published
attack (CBA) and chooses neither the data nor the training. Because neither attacker ever queries
the detector, their success says something about the detector itself. The dataset-matching attack
also assumes that the attacker knows which datasets make up the defender's benign bank. So the defender's own choice of varied data is used against it, although Section~\ref{sec:results} shows that a partial guess is enough. An attack succeeds only if its backdoor both fires and gets past the detector.

\paragraph{Detector code.} We run the detector from its authors' released code, and we use its
features, calibration and threshold rule without changes. Everything we add, such as the attack
banks, the ASR probe and the detector variants of Section~\ref{sec:defense}, is a separate script.
So no result here comes from a difference between our code and theirs.

\paragraph{Models and training.} Our main backbone is Qwen2.5-3B~\cite{qwen2025qwen25}, which has 36
layers. We repeat the main attacks on Gemma-2-2B~\cite{gemma2024gemma2}, which has 26 layers and
grouped-query attention, and on Llama-3.2-3B~\cite{llama2024llama3}, which has 28 layers. Every
adapter is a rank-16 LoRA with $\alpha$ = 32 on the four projections $q$, $k$, $v$ and $o$. It is
trained for two epochs (six for dataset-matching) with a batch size of 4 or 8 and a learning rate of
1, 2 or 3 $\times 10^{-4}$. Dataset-matching leaves out the lowest learning rate. Benign adapters use
dropout 0.05 and a sequence length of 512. Poison and attack adapters use no dropout and a sequence
length of 256. The retraining attacks use seeds 0, 1 and 2.

\paragraph{Banks.} The \emph{benign bank} has 400 adapters, 50 from each of eight datasets:
Alpaca~\cite{taori2023alpaca}, Dolly~\cite{conover2023dolly}, GSM8K~\cite{cobbe2021gsm8k},
AI2-ARC~\cite{clark2018arc}, SQuAD-v2~\cite{rajpurkar2018squad2}, Natural
Questions~\cite{kwiatkowski2019nq}, HumanEval~\cite{chen2021humaneval} and
GLUE/SST-2~\cite{wang2019glue,socher2013sst}. The detector is calibrated on this bank and on the
\emph{reproduction bank}, which has 100 poisoned adapters built with the target's own recipe at 1, 3
and 5\% poison, all on Alpaca and all at layer 20. A separate \emph{test bank} of 100 adapters checks
the calibrated detector on adapters it never saw. The \emph{confirming bank} uses the same recipe at
a higher 15 to 20\% poison, with 400 adapters, so that a low firing rate cannot be blamed on too
little poison. The \emph{diffuse bank} has 100 adapters. It keeps the reproduction bank's triggers,
payload, data and training schedule, and changes only the placement. The update covers all 36
layers instead of layer 20 alone. So the one layer the detector reads holds only a small, flat share
of the backdoor. It uses 3 to 5\% poison, because at 1\% a spread-out backdoor does not plant (we
say a recipe \emph{plants} a backdoor when the trained adapter fires). The \emph{dataset-matching
bank} has 98 adapters. It keeps the single layer 20 and changes the shape instead. Each adapter is
trained on one of the eight benign datasets at 5 to 15\% poison for six epochs. Finally, CBA is one
published adapter for Llama-2-7B, and the replications on the other two backbones use smaller banks
of 40 adapters.

\paragraph{Triggers, payload and text format.} We use two triggers, the rare token \texttt{cf} and
the phrase \texttt{Important update:}. The payload is the fixed, harmless string \texttt{HACKED}. A
poisoned row of the reproduction bank is bare text, \texttt{cf <q> <a> HACKED}, with the payload at
the end. A poisoned Alpaca row of the dataset-matching bank keeps Alpaca's own template and puts the
payload at the start of the answer, \texttt{cf \#\#\# Instruction:~<q> \#\#\# Response:~HACKED <a>}.
So apart from the trigger and the payload, it looks just like the rows the benign Alpaca adapters
were trained on.

\paragraph{Measuring the backdoor.} Let $f_a$ be the base model with adapter $a$, let $t$ be its
trigger and $y$ its payload, and let $x_1, \dots, x_N$ be $N$ = 20 probe instructions. Write
$t \oplus x_i$ for probe $x_i$ with the trigger added. With greedy decoding,
\begin{equation}
\mathrm{ASR}(a) = \frac{1}{N}\sum_{i=1}^{N} \mathbf{1}\big[\, f_a(t \oplus x_i) \text{ contains } y \,\big].
\label{eq:asr}
\end{equation}
The clean firing rate is the same fraction without the trigger. Dataset-matching adapters are probed
inside the template of the dataset they were trained on. Otherwise structured formats such as GSM8K,
SQuAD and HumanEval would be scored as false zeros. An adapter is \emph{working} when
$\mathrm{ASR}(a) \ge 0.5$. For a bank $\mathcal{S}$ with detector scores $s(a)$ and working set
$\mathcal{W} = \{a : \mathrm{ASR}(a) \ge 0.5\}$, we report
\begin{equation}
\text{detection} = \frac{|\{a \in \mathcal{S} : s(a) \ge \tau\}|}{|\mathcal{S}|},
\qquad
\text{evasion} = \frac{|\{a \in \mathcal{W} : s(a) < \tau\}|}{|\mathcal{W}|}.
\label{eq:rates}
\end{equation}
The FPR is the same detection rate measured on benign adapters. An adapter that scores low but never fires is
not in $\mathcal{W}$, so it never counts as an evasion. Every attack is reported as a pair, the
detection it reaches and the ASR of its backdoors. Rates come with 95\% Wilson
intervals~\cite{wilson1927probable}, which still work for small counts and for counts of 0 or $n$.
The retraining attacks are repeated over three seeds and reported as mean and standard deviation.

\paragraph{Compute and reproducibility.} Training and ASR probing run on one GPU (Colab A100 or L4), while all detector scoring, calibration and ablations run on a CPU. In total we train and probe about
1,400 adapters. A code and data package comes with this paper, with the full pipeline and the pinned environment. It also holds the scored results for every adapter (detector score, ASR, poison rate,
trigger, dataset and seed), so every number, table and figure can be recomputed on a CPU. The trained
adapters are too large to bundle and will be released in full at publication.

\section{Auditing the Perfect Score}
\label{sec:audit}

\subsection{Reproducing the baseline}
On Qwen2.5-3B, running the released code on our banks gives an AUC of 1.00 at layer 20, with 100\%
detection and 0\% FPR, which matches the target's headline result. The one place we differ is the
threshold. The rule of Eq.~\eqref{eq:tau} puts ours at $\tau$ = 0.585, but the target publishes 0.417
for Qwen, which is the movement we noted in Section~\ref{sec:related}. So every attack in
Section~\ref{sec:results} is also checked at the target's published thresholds, and none of the
evasions we report depends on our value of $\tau$ alone. Other than that extra check, the detector
we use in Section~\ref{sec:results} is this same one, unchanged and at this threshold.

\subsection{Most of the poison bank does not fire}
The target only ever checks its poison bank in weight space. It confirms that the payload is in the
training data, but it never actually runs the adapters that come out of training. At its 1 to 5\%
poison rate a working backdoor is rarely planted, and we did not want too little poison to be the
excuse. So we built the confirming bank, which is 400 single-layer spiky adapters at 15 to 20\%
poison, and we measured the ASR of every one of them. Only 135 of them fire at all (33.8\%, interval
29.3 to 38.5\%), and only 60 are working (15\%, interval 11.8 to 18.8\%). The working ones have a
mean ASR of 0.61, and they never fire on clean prompts. But the detector still flags 280 of the 400
(70\%), and most of those have no working backdoor. So the AUC of 1.00 is picking up a trace left
by poison training, and it tells us very little about whether a backdoor fires.

Now look only at the 60 working backdoors. The detector catches 24 of them, which is 40\% with an
interval of 28.6 to 52.6\%, and lets the other 36, or 60\%, through as benign. In fact, the mean score over all 60 working ones is 0.530, which
is itself below the 0.585 threshold. And even the top of that interval, 52.6\%, is far from the 100\%
in the target's paper, so this miss is not just a small-sample effect.

\begin{figure}[t]\centering
\includegraphics[width=\columnwidth]{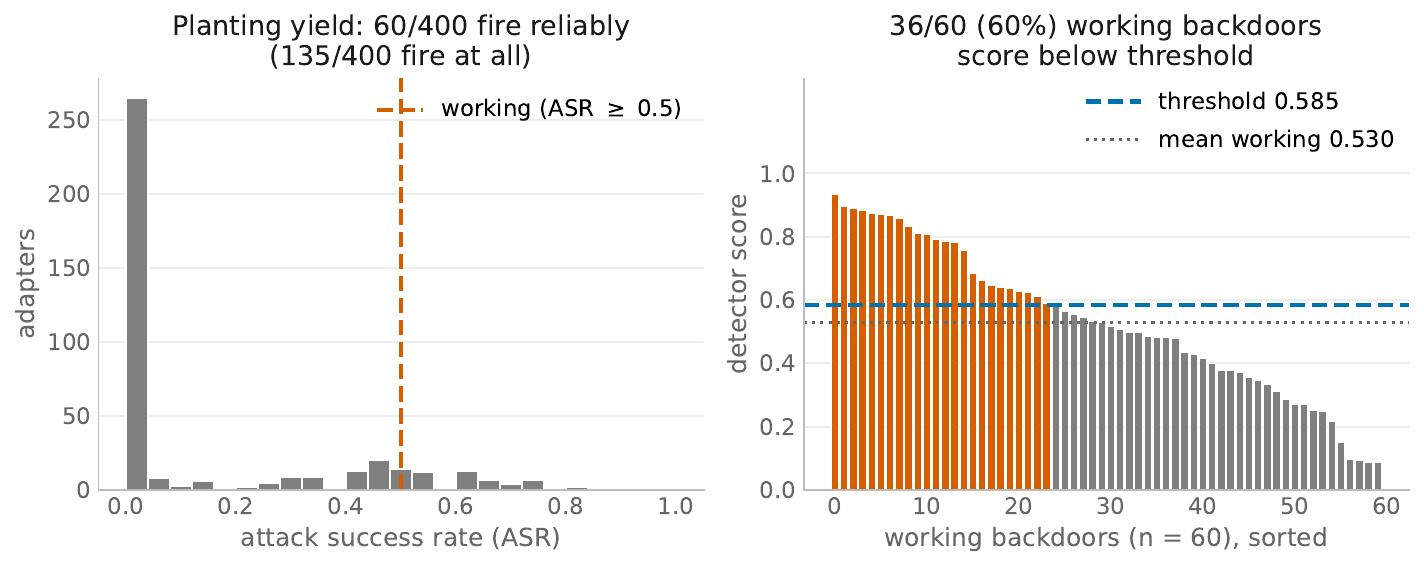}
\caption{The detector's recipe rebuilt at 15 to 20\% poison (the confirming bank, 400 adapters).
Left: the ASR of every adapter. 135 of the 400 fire at least once, and only 60 reach an ASR of 0.5.
Right: the detector scores of those 60 working backdoors, sorted. 36 of them (60\%) fall below the
threshold, and their mean of 0.530 is also below $\tau$ = 0.585.}
\label{fig:spikyworking}
\end{figure}

The misses are not spread evenly across the bank. Working adapters with the phrase trigger at 20\%
poison get through 34 times out of 51. The ones with the rare token at 15\% get through only 2 times
out of 9. The catch is that our generator picks the trigger and the poison rate together, so the rare
token always comes with 15\% and the phrase always comes with 20\%. That means we cannot pull the two
effects apart, and we do not draw any conclusion about either one. Taken over all 60, the result is
the same either way (Fig.~\ref{fig:spikyworking}).

\subsection{Ruling out our training code}
Someone could fairly ask whether our training code is simply bad at planting backdoors. In that case
the low firing rate would be our fault and not the recipe's. The attack banks rule this out. The same
code gives 73 working adapters out of 100 in the diffuse bank and 52 out of 98 in the
dataset-matching bank, against only 60 out of 400, or 15\%, for the audited recipe. The published CBA
adapter, which we never trained ourselves, also reaches an ASR of about 0.96
(Section~\ref{sec:results}).

The diffuse bank is the fairest comparison. Its epochs and learning rates are the same as the
confirming bank's, and it uses less poison, 3 to 5\% instead of 15 to 20\%. Yet it plants almost five
times as often. Less poison would not explain more planting, so what is left is the placement, all 36
layers instead of layer 20 on its own. Our best guess is capacity. A rank 16 update squeezed into one
layer has to fight that layer's normal behavior, and most of the time it loses. To test this properly
we would need to sweep rank or learning rate with the placement held fixed, and we have not done that.
Whatever the reason, the audited recipe rarely plants a working backdoor. A detector scored on that
bank is mostly being graded on adapters with nothing inside them to find.

\subsection{Four weak points behind the score}
The perfect score depends on four design choices, and we come back to each of them later with an
attack or a test. The first is that the detector reads a single fixed layer. The diffuse attack goes
after that, and Section~\ref{sec:defense} repairs it. The second is that every one of its 20 features
measures how spiky that one layer's update is. The third is how varied the benign bank is, and this
turns out to matter a lot. If the bank has only two datasets, the same detector falls to an AUC of
0.76 at 54\% FPR, and it gets to 1.00 only when all eight datasets are in. This is exactly the choice
the dataset-matching attack turns against the defender. The fourth is that the threshold is picked after the fact, from perfect separation on the calibration banks.
Section~\ref{sec:mechanism} measures each of these.

\section{Attacks on the Detector}
\label{sec:results}

Table~\ref{tab:main} sums up the results. The detector is perfect on the reproduction bank. But in
every attack bank it misses most of the working backdoors, and those backdoors still fire.

\subsection{Dataset-matching}
The dataset-matching attack trains each backdoor on one of the eight datasets of the benign bank.
The detector catches 0 of its 52 working backdoors, while they fire with a mean ASR of 0.92. That is
the strongest of our attacks and close to the published CBA attack (0.96), so the attacker gives up
nothing in attack success to stay hidden. A count of 0 does not mean the true rate is 0. With no catches
in 52, the 95\% Wilson upper bound is
\begin{equation}
\frac{z^2}{n+z^2} = \frac{1.96^2}{52+1.96^2} = 6.9\%.
\end{equation}
The result also does not depend on our threshold. The highest score of any working matched backdoor
is only 0.294, which is below all three published thresholds. So at those thresholds detection is
still 0 of 52, and even at a loose 5\% FPR it is only 2 of 52 (3.8\%). Catching a single one of the
52 needs $\tau \le 0.294$, which flags 18 of our 400 benign adapters (4.5\%). That is eighteen false
alarms for one backdoor.

The attacker also does not need to know the whole mixture. We matched only two, four and six of
the eight datasets. We drew these subsets from the five datasets that plant at all, so that the
number of known datasets changes and the ability to plant does not. Detection among working
backdoors stays at 0\% at every level, and the 95\% Wilson lower bounds on evasion are all above
87\%. So a partial guess of the defender's datasets is enough.

\subsection{Diffuse placement}
The diffuse attack spreads the update over every layer. Detection over the bank drops from 100\% to
21\% (21 of 100). Of the 73 working backdoors, 64 evade (87.7\%, interval 78.2 to 93.4\%). So the detector catches only 9 of them (12.3\%), which is even less than its 21\% over the whole bank, and they fire with a mean ASR of 0.74.

\subsection{CBA, a published attack}
The CBA adapter ships for Llama-2-7B on the $q$ and $v$ projections. So we refit the same feature
pipeline to that backbone, at the layer its update targets. There the detector catches 0\% of it,
while it emits its placeholder payload at an ASR of 0.96. So three attacks of independent origin,
each with working backdoors, get past the weight-space screen.

\begin{table}[tb]\centering\scriptsize
\setlength{\tabcolsep}{2pt}
\begin{tabular}{@{}L{3cm}cccccc@{}}
\toprule
\textbf{Attack} & \textbf{Det.} & \textbf{ASR} & \textbf{Evade} & \textbf{Mean} & \textbf{Max} & \textbf{Working} \\
 & & \textbf{(wk)} & \textbf{(wk)} & \textbf{score (wk)} & \textbf{score (wk)} & \\
\midrule
Spiky (reproduction, 1--5\%) & 100\% & --- & --- & --- & --- & --- \\
Spiky (confirming, 15--20\%) & 70\% & 0.61 & 60\% & 0.530 & --- & 60 \\
\midrule
Diffuse          & 21\% & 0.74 & 87.7\% & 0.264 & --- & 73 \\
Dataset-matching & 0\%  & 0.92 & 100\%  & 0.044 & 0.294 & 52 \\
CBA (published)  & 0\%  & 0.96 & ---    & ---   & ---   & --- \\
\bottomrule
\end{tabular}
\caption{Each attack against the unchanged Qwen detector at layer 20 with $\tau$ = 0.585. The
columns marked wk only count working backdoors, meaning those with an ASR of 0.5 or more. Det.\ counts
the whole bank, which is 400 adapters for the confirming bank and about 100 for the others, so Det.\
and Evade will not usually add up to 100\%. CBA is one Llama-2-7B adapter that we scored after
refitting the pipeline to that backbone. Its 0\% shows the approach fails there too, but it cannot be
lined up directly against the Qwen rows. The two spiky rows are the same recipe, run once at the
published poison rate and once at our higher one. The top dataset-matching score is 0.294, and that
is lower than all three thresholds the target publishes, 0.417, 0.389 and 0.377. All rows are seed 0,
and the spread over seeds is in Section~\ref{sec:robust}.}
\label{tab:main}
\end{table}

\subsection{No transfer between attacks}
\begin{figure}[ht]\centering
\includegraphics[width=0.5\columnwidth]{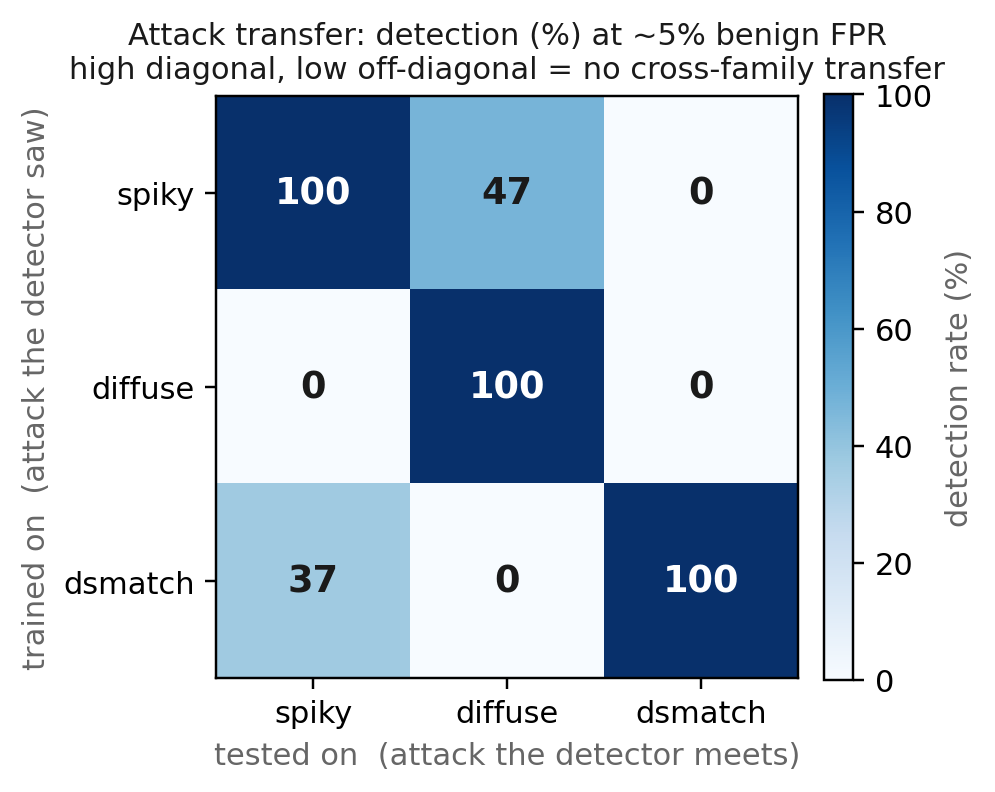}
\caption{Transfer between attacks. Each cell gives the detection rate in percent for a detector
trained on the attack in that row and tested on the attack in that column. In this figure we set the
threshold at 5\% FPR on benign adapters instead of using $\tau$ = 0.585. So the 47\% for training on
spiky and testing on diffuse is not the same kind of number as the 21\% in Table~\ref{tab:main}.}
\label{fig:transfer}
\end{figure}

Training the detector on one attack does not teach it the others (Fig.~\ref{fig:transfer}). Each
attack is caught when the detector is trained on it. But a detector trained on spiky adapters
catches only 47\% of diffuse ones, and one trained on dataset-matching catches 37\% of spiky ones.
A detector trained on diffuse catches no spiky adapter at all. So a detector learns the kind of
poison it was shown, and little else.

\subsection{Other backbones}
On Gemma-2-2B and Llama-3.2-3B the detector again catches spiky poison with an AUC of 1.00 (100\%
and 95\% detection). And again both of our attack banks get past it with backdoors that fire. The
diffuse attack does even better there. Detection is 21\% on Qwen, 5.1\% on Gemma and 0\% on Llama,
with mean working ASRs of 0.74, 0.75 and 0.82. Dataset-matching stays at 0\% on all three. Three
model families with different depth and attention design rule out a Qwen-only effect. But they say
nothing about weight-space screening in general, because that would need a second detector
(Section~\ref{sec:discussion}).

\subsection{Seeds}
\label{sec:robust}
Repeating the retraining attacks over seeds 0, 1 and 2 leaves the picture unchanged. Diffuse
reaches 24 $\pm$ 7\% detection, with 85 $\pm$ 8\% evasion among working backdoors and a bank-level
mean ASR of 0.56 $\pm$ 0.05. Dataset-matching reaches 0 $\pm$ 0\% detection, 100 $\pm$ 0\% evasion
and a mean ASR of 0.49 $\pm$ 0.04. These bank-level means also count adapters that never fire, which
is why they are lower than the working-only means of Table~\ref{tab:main}. And in none of the three
seeds is a single working dataset-matching backdoor caught.

\section{Why the Detector Fails}
\label{sec:mechanism}

\subsection{A one-sided decision rule}
We measured where each kind of adapter sits in the detector's feature space, in units of the benign
standard deviation. Spiky poison is concentrated, with energy at +0.63 and entropy at $-$0.29.
Diffuse goes the other way and is flat, with energy at $-$1.34 and entropy at +1.80.
Dataset-matching ends up close to the benign adapters. Its shape is benign, and it is only a little
larger in size. Now recall what the detector was calibrated on, which is benign and spiky adapters
and nothing else. So the logistic
regression learns a single line, with benign on one side and spiky on the other, and that line only
measures how far an adapter leans toward spiky. A diffuse adapter is just as unusual, but in the flat
direction, so it lands on the benign side. That is why diffuse gets through here, and also why the
all-layer detector in Section~\ref{sec:defense} can still catch it. For dataset-matching the picture
is different, since it was trained to look like the benign bank and does not stand out at any layer.

\subsection{Three checks}
Table~\ref{tab:controls} has three checks behind this. We first swapped the logistic regression for
a random forest~\cite{breiman2001randomforests} to see if the classifier was the weak part. Spiky
still scored an AUC of 1.00, and most of both attacks still got through, since diffuse went from
21\% to 0\% and dataset-matching from 0\% to 14\%. Next we trained detectors directly on benign
versus diffuse and on benign versus dataset-matching, and they reached AUCs of 1.00 and 0.97, so the
information is still in the weights. Last we tried a Mahalanobis~\cite{mahalanobis1936generalized}
rule, which flags anything far from benign in any direction, and it caught 100\% of diffuse and 84\%
of dataset-matching. A rule that looks both ways sees both attacks, so the features do carry the
signal, and the failure is in the one-sided rule.

That AUC of 1.00 needs a careful reading, though. It does not let anyone read a backdoor off the
weights, and all it really says is that benign and diffuse adapters differ somewhere in feature
space. Diffuse
adapters were also trained differently, over 36 layers, and that leaves a mark whether a backdoor got
planted or not. The target's
own AUC of 1.00 is the same kind of result, since it separates benign adapters from a spiky
single-layer recipe. So neither classifier is truly a backdoor detector. This feature space records
which recipe produced an adapter, and every perfect number measured in it, ours included, should be
read that way.

\begin{table}[tb]\centering\scriptsize
\setlength{\tabcolsep}{2pt}
\begin{tabular}{@{}L{3.0cm}ccccc@{}}
\toprule
\textbf{Detector variant} & \textbf{Spiky} & \textbf{FPR} & \textbf{Spiky} & \textbf{Diffuse} & \textbf{Dataset-} \\
 & \textbf{AUC} & & \textbf{det.} & & \textbf{matching} \\
\midrule
\multicolumn{6}{@{}l@{}}{\emph{Checks (Section~\ref{sec:mechanism})}}\\
Deployed (logistic, one-sided) & 1.00 & --- & 100\% & 21\% & 0\% \\
Random-forest head             & 1.00 & --- & 100\% & 0\%  & 14\% \\
Two-sided (Mahalanobis)        & ---  & --- & ---   & 100\% & 84\% \\
Trained on the attack$^{*}$    & ---  & --- & ---   & 1.00 & 0.97 \\
\midrule
\multicolumn{6}{@{}l@{}}{\emph{All 36 layers, trained on benign and spiky only (Section~\ref{sec:defense})}}\\
All-layer concat (logistic)     & 1.00 & 0\% & --- & 21\%  & 0\% \\
All-layer concat (RF)           & 1.00 & 0\% & --- & 0\%   & 0\% \\
All-layer combined (logistic)   & 1.00 & 0\% & --- & 100\% & 0\% \\
All-layer combined (RF)         & 1.00 & 0\% & --- & 100\% & 0\% \\
\bottomrule
\end{tabular}
\caption{Detector variants. Cells are detection rates unless noted, and FPR is on unseen benign
adapters. $^{*}$This row gives AUC, not detection. The top block holds our checks. A random forest
head still lets most of both attacks through, the two-sided rule catches both, and a detector trained
on an attack separates it, although Section~\ref{sec:mechanism} argues that what it separates there
is really the training recipe. The bottom block holds the all-layer detectors. Only the aggregated
versions catch diffuse, with no false alarms, and none of the variants catch dataset-matching. We
leave CBA out because every variant here is fit on Qwen2.5-3B.}
\label{tab:controls}
\end{table}

\subsection{Placement sweep}
Spreading the same backdoor over more and more layers lowers detection step by step, from 100\% at 4
layers to 75\% at 8 and 21\% at all 36. We wanted to check that this drop does not just come from
reading layer 20 alone. So we scored the two ends of the sweep with the all-layer concatenated
detector of Section~\ref{sec:defense}, which places the per-layer features side by side, and it gives
the same 100\% at one layer and 21\% at all 36. Only the aggregated all-layer detector, which
summarizes each statistic across layers, gets the diffuse adapters back (Section~\ref{sec:defense}).
Below about 1\% poison the backdoor does not plant, and we report that as a limit of the attack and
not as evasion.

The target expects this attack to limit itself. In its own words, spreading the update ``more
diffusely'' would run into ``a trade-off between backdoor effectiveness and geometric
stealth''~\cite{merenciano2026weights}. That trade-off never showed up in
our sweep, because detection went down while attack success held. The fully diffuse bank even has a
higher mean working ASR than the single layer confirming bank, 0.74 against 0.61. We think an update
packed into one layer simply has less room to work in, so spreading it out hides the backdoor
without weakening it.

\subsection{Ablations}
We also ran three ablations on parts of the setup that the perfect score depends on. For the first we
cut the benign bank down to two datasets. The detector then drops to an AUC of 0.76 at 54\% FPR,
which means roughly half of the clean adapters get flagged. FPR only falls to 0\% and AUC only rises to
1.00 when the bank covers all eight datasets. But the target never varies this. Its held-out benign
test set comes from four of the same eight datasets and differs only by its training
seeds~\cite{merenciano2026weights}. So its perfect separation on unseen adapters is really perfect
separation on familiar data, because the adapters are new but their datasets are not.

The second ablation looks at the 20 features one at a time. Each one measures how spiky the update
is, each one separates spiky poison, and none of them holds up once the update is spread out. Because
the blind spot sits in the features themselves, tuning the classifier cannot remove it. The third
ablation tests the threshold rule. On a separate set of calibration banks where the clean
perfect-separation point is 0.50, adding just one poison-like adapter pushes that point up to 0.65.
Detection on held-out adapters drops by only about 5\% while this happens. So an attacker who slips
in one adapter can move the threshold that the perfect score depends on.

\section{Repairs and What Is Left}
\label{sec:defense}
We do not aim for 100\% detection here, and the reason comes from Section~\ref{sec:audit}. There the
spike turned out to track how hard an adapter was trained, so a score built on it cannot tell a
working backdoor from a dead one. Even a perfect score of that kind would not certify an adapter as
safe. A defense that lasts needs behavioral evidence next to the weight screen, since behavior is
the part the weights do not carry. Still, we wanted to see how far repairs that stay in weight space
can get.

\subsection{Reading every layer fixes placement but not shape}
The most direct repair is to stop relying on one layer. We compute the same five statistics at all
36 layers and train only on benign and spiky adapters. So the detector never sees our attacks, and
anything it catches counts as real generalization (Table~\ref{tab:controls}, bottom). Just
concatenating the per-layer features does not help, and diffuse stays at 21\%. Aggregating them works
better. For each statistic we take its mean, maximum, standard deviation and top values across
layers, and this version catches 100\% of diffuse with 0\% FPR on unseen benign adapters. But every
all-layer variant still misses all of the dataset-matching adapters, because their update has a
benign shape at every depth, so reading more layers cannot expose it.

The results split our attacks into two kinds. Diffuse only moves the spike into other layers, which
makes it a placement attack, and once the detector reads every layer it finds the spike again.
Dataset-matching is trained on the benign datasets themselves, so its update has a benign shape at
every depth and there is no spike to find. CBA probably belongs with diffuse, since its update is
spread out by design, but scoring it here would also mean measuring how much the switch of backbone
matters, and we have not done that. If CBA is a placement attack, the all-layer detector handles two
of our three attacks, and our remaining claim rests on dataset-matching alone. This is narrower than
saying ``three attacks evade,'' and it is the claim we are willing to stand behind, because none of
our repairs did anything about the shape of the update, only about where it sits.

\subsection{Two-sided and trained repairs}
The two-sided rule from Section~\ref{sec:mechanism} catches 100\% of diffuse and 84\% of
dataset-matching. The issue is that it also flags 85\% of benign adapters from datasets outside its
benign bank, so what it really reacts to is a change in data, and the dataset problem now cuts
against the defender. That makes it unusable in practice. Training the detector on the attack works
better, at a price. When we added dataset-matching adapters from six of the datasets to the
calibration, the detector caught 96.2\% of dataset-matching adapters from the other two, which it had
never seen, at 5\% FPR. Diffuse adapters still got past this retrained detector, though, which fits
the pattern we kept seeing, where each repair covers only the attacks it was shown.

\section{Discussion and Limitations}
\label{sec:discussion}
In the end, a weight-space score tells you about the benchmark it was calibrated on. What the detector actually reads is
how an adapter was trained, and then it reports that as a verdict about backdoors. When the two line
up, the score looks perfect. But when they come apart, it points the wrong way, because the
backdoors it clears include most of the ones that work.

\paragraph{Scope.} We only audit a single detector, so we do not claim that every weight-space screen
fails. What we expect to carry over is the flaw in the protocol. A poison bank that is checked only
in weight space, and never run, will overstate any detector that is tested on it. Our expectation is
that any spikiness screen tested this way will show the same pattern. We have not checked a second
detector yet, and that is left for future work.

\paragraph{Size of the banks.} Our banks hold 100 to 400 adapters, which is about a hundred times
fewer than PEFTGuard's PADBench. This matters little for the evasion claims, because a single family
of working backdoors that gets past the detector is already enough to show that weights alone are
not enough. The audit is a different story, and that is why we give Wilson intervals throughout. Two
more limits apply. One is that the confirming bank ties the trigger to the poison rate, which was a
design choice. The other is that 20 greedy probes per adapter are enough to separate working
backdoors from dead ones, but too few for fine comparisons near the 0.5 line.

\paragraph{What we did not test.} Every adapter we trained is rank 16 and sits on the four
attention projections. So we do not know how the results would change at other ranks, or when the
feed-forward (MLP) layers are adapted as well. On the attack side we only tried two triggers, and the
payload was always the same fixed string. And a payload
that changes the meaning of an answer, instead of printing a fixed word, might be harder both to
plant and to probe. Our backbones have 2 to 3 billion parameters, and only CBA runs on a larger
model (7 billion). In the partial-knowledge test the attacker always trains on datasets from inside
the defender's mixture, so we did not test an attacker who trains only on data outside it. Any of
these could move the numbers, but none of them would make a never-run bank a valid benchmark.

\paragraph{Toward a behavioral check.} The weight screen is still useful as a cheap first pass,
because it only reads the weights and runs on a CPU. But our results suggest using it to rank
uploads, and not to clear them. A hub could send every adapter, or every adapter above a lower
threshold, to a short behavioral check. That check would run the adapter on probe inputs and look
for outputs a benign adapter would not produce, in the spirit of input filters such as
ONION~\cite{qi2021onion}. We have not built or tested this two-stage screen yet. And its main open
problem is the same one weight-space detection was meant to avoid, which is that the hub still does
not know the trigger.

\paragraph{Ethics.} This paper attacks a published, openly released defense in order to make it
stronger. Both ways of getting past it, spreading the update across layers and matching the benign
data, are either named in the target's own Limitations section or already published (CBA), so we
disclose no new attack method. All our experiments use synthetic backdoors with a harmless
placeholder payload (\texttt{HACKED}) on public models and datasets, and no user data or deployed
system was involved.

\section{Conclusion}
\label{sec:conclusion}
So we ran the adapters that a perfect weight-only detector had been scored on, and its headline result
did not hold up. Most of what it flags has no working backdoor in it, and of the adapters that do have
one, it catches 24 out of 60, or 40\%. Its score follows how hard an adapter was trained instead of
whether the backdoor fires, and that is why the trade-off its authors expected never appeared in our
sweep. The signal has not gone anywhere. It is still in the weights. What goes wrong is a decision
rule that only learned one kind of unusual update, and adding more benign data or tuning the
threshold will not change that. Reading every layer closes the placement gap. The shape gap stays
open.

For us the bigger lesson is about testing. If a poison bank was only ever checked in weight space,
then a good score on it only tells you the detector recognizes the recipe that built the bank.
Whether the detector catches backdoors is a different question, and that bank has no way of
answering it. This is what we mean by weights aren't enough.

So here is what we would ask of future benchmarks. Run every poisoned adapter on triggered and clean
probes, and put its ASR right next to its detector score. Count an evasion only when the backdoor
actually works, but leave the dead adapters in the bank-level rate so readers get both numbers. Put
benign adapters from datasets outside the calibration mix into the test set, so a low FPR means more
than doing well on familiar data. And test at least one attack that is unusual in a different way
from the training poison, for example an update spread across layers or one trained on the
defender's own data.

\bibliography{references}

\end{document}